\documentclass[%
 reprint,
 amsmath,amssymb,
 aps,
]{revtex4-2}

\usepackage{graphicx}
\usepackage{dcolumn}
\usepackage{bm}

\begin{document}

\preprint{APS/123-QED}

\title{A Quick Guide to Bootstrap Positivity Before the Age of SDP-Algorithms}

\author{Carlos R. Handy}
\affiliation{Department of Physics \\
Texas Southern University\\
Houston, TX USA}

\date{\today}

\begin{abstract}
{\it Bootstrap Positivity} (BP) has emerged over the last few years as a promising new computational paradigm for solving problems in conformal field theory, matrix quantum mechanics, and conventional quantum mechanics. This has been stimulated by the brilliant appreciation by Lin (J. High Energy Phys. 2020,90, (2020)),  Han et al (Phys. Rev. Lett. 125, 041601 (2020)), and others that certain physical systems admit a {\it moment equation} formulation for the underlying positive/nonnegative configurations, and these in turn can be solved for the discrete state energies through the well known Moment Problem positivity constraints, yielding converging lower and upper bounds to the discrete state energies. This perspective has been stimulated by the advent of Semi-Definite Programming Algorithms (SDPA), beginning in 1995. Modern practitioners of Bootstrap Positivity make use of SDPA to ascertain the necessary feasibility (i.e. existence or nonexistence) of the underlying convex solution set. However, this approach is not necessary, and alternative methods such as {\it Outer Approximation and Cutting Plane Methods} developed decades earlier, within the context of {\it Linear Programming}, can be used. Indeed, this approach was used in the first {\it Positive Bootstrap} formulation prior to the advent of SDPA. It is called the Eigenvalue Moment Method (EMM), introduced a decade earlier by Handy and Bessis (Phys. Rev. Lett. 55, 931 (1985)), and Handy et al (Phys. Rev. Lett. 60, 253 (1988); ibid Phys. Rev. A 37, 4557 (1988)). The EMM formalism is identical to BP except for its use of non SDPA related algorithms. In this abbreviated review we comment on EMM's effectiveness, when applied to Schrodinger representations of quantum mechanics, compared to various BP formulations by Berenstein and Hulsey (Phys. Rev. E 107, L-053301 (2023)), etc., as well as the work by Kahn and Rathod (Phys. Rev. D 111, 105005 (2025)), who misrepresent earlier works in the application of EMM to various non-Hermitian systems by Handy (J. Phys. A: Math. Gen 34, L271 (2001)) and Handy and Wang (J. Phys. A: Math. Gen 36, 11513 (2003)).
\end{abstract}

\maketitle


This is a critical commentary on the various, and numerous, recent works that have appeared on  {\it Quantum (Positivity) Bootstrapping} (QPB)  with application to Matrix Quantum Mechanics, conformal field theory and string theory (Lin \cite {Lin}, Han et al \cite{Hartnoll}),  and conventional Quantum Mechanics  for both Hermitian and non-Hermitian systems ( Berenstein and Hulsey \cite{BH-SDP-1, BH-SDP-2,Beren-Stieltjes,Beren-scat}, Kahn and Rathod  \cite{KR}).  

QPB makes novel use of operator algebras to transform appropriate quantum systems, with nonnegative configurations for the discrete states, into a power moment representation (i.e. a  {\it Moment Equation}) on which the {\it Moment Problem}  positivity constraints can be applied \cite{ST}. The most famous of these are the nonlinear Hankel-Hadamard (HH) determinantal constraints (Hamburger, Stieltjes, Hausdorff, Trigonometric), which must be positive, and which are equivalent to a positive semi-definite form (involving the unconstrained moment variables $u_\ell$): 
\begin{eqnarray}
 {\cal M}_E({\overrightarrow u}) \succeq 0,
\end{eqnarray}
where ${\cal M}_E({\overrightarrow u}) \equiv M_0(E) + \sum_{\ell=1}^{m_s} M_\ell(E) u_\ell$, involving symmetric matrices parameterized by the energy, $E$. The convex solution set to  Eq.(1) is denoted by ${\cal U}_E$. By determining its existence (feasibility, ${\cal U}_E \neq \emptyset$), or non-existence (infeasibility, ${\cal U}_E = \emptyset$), one can constrain the discrete state energy into a feasibility interval, $E \in (E_L, E_U)$, whose endpoints define the respective lower and upper bounds. These in turn converge geometrically, with the order of the HH expansion (dimension of ${\cal M}_E$), regardless of the coupling strength of the underlying problem. This is the principal structure of what is referred to here as {\it Positivity Quantization}.

QPB researchers incorrectly claim, explicitly, or implicitly by their omissions of proper citations, as enumerated below, that the era of {\it moment method positivity quantization} began around 1995-2000 due to the work by Alizadeh and others \cite{Ali, VB} on  Semi-Definite Programming (SDP) theory, and its  algorithmic evolution (Mathematica adopted it in 2019 through version 12.0). What they forget is that SDP optimization has two phases: (i) establishing feasibility of the underlying convex domain, ${\cal U}_E$; and (ii) optimizing a given linear objective function over this domain with nonlinear boundaries. However, {\it Bootstrap Positivity} (QPB) solely depends on the former (feasibility); and one does not need SDP algorithms to implement it. There are other methods, such as a Linear Programming based {\it Outer Approximation and Cutting-Plane Method} (OACPM) \cite{K,DG}, that are just as capable in establishing feasibility, and became the cornerstone of another positivity quantization formalism identical in every other way to QPB. It is referred to as the Eigenvalue Moment Method (EMM: Handy et al \cite{HB1, HB3, HB2}), and was introduced at least a decade before SDP optimization analysis was formulated, with accessible algorithms. The literature on EMM is broad and readily available in the established physics journals. Furthermore, almost every type of QPB problem published, as applied to Quantum Mechanics, has already been addressed in terms of EMM. Having said this, it is recognized that modern codes will be more efficient than OACPM, particularly for large systems; however, all that QPB does with respect to Schrodinger representations of quantum mechanics has already been implemented through EMM before SDP optimization algorithms were introduced. 

The work by Han et al \cite{Hartnoll} does not use SDP methods.  Instead, they sample the independent moment variable space and compute the convex-down function, ${\cal V}_E({\overrightarrow u}) \equiv {\rm Minimum\ Eigenvalue}\Big( {\cal M}_E({\overrightarrow u})\Big)$, to some fixed matrix dimension order \cite{Giraud}. This alternative approach is also the focus of the  {\it Volcano Function} formalism of Handy et al \cite{Volcano}. That is, as the energy varies this function {\it emerges} (becomes positive), stays positive, and subsequently {\it submerges} (becomes negative). These in turn define the eigen-energy bounds. This is best visualized for the sextic anharmonic oscillator potential \cite{Volcano}). These sampling methods are also ideal for nonlinear moment equations as discussed in \cite{H1987A}. 

The BPQ approach only works with the moments of the probability density, $|\Psi|^2$, since it relies on expectation values based on  operator algebras to generate the desired moment equations. The EMM formalism is more versatile because it can work with either the probability density \cite{H1987A, H1987B}; or the probability amplitude, $\Psi$, when the signature properties of the  bound state are  known \cite{HB1,HB2,HB3}. This is because EMM is an analytic formulation explicitly working with the differential form of the physical equations. Because of this, for the bosonic ground state (which must be positive or nonnegative), the EMM bounds should converge faster, by modest, or significant, orders of magnitude, than the BPQ generated bounds. 

In Table I we give one simple example based on the recent Stieltjes HH Moment Problem formulation for the Bohr-potential as considered in Ref. \cite{Beren-Stieltjes} (i.e. Eq.(4)). Since the problem is defined on  the nonnegative axis, the only correct moment formulation is that of the Stieltjes Moment Problem (with two sets of HH determinants). There is no natural incentive to pursue a Hamburger formulation, as is done in Ref. \cite{Beren-Stieltjes}, since this corresponds to nonnegative configurations on the entire real axis. Hausdorff HH conditions involve three families of determinants, for configurations on compact domains \cite{HTrallero}.

\begin{table}[t] 
\caption{\label{tab:example}
Size of feasible energy interval obtained by EMM or BPQ for Bohr potential. $\Psi_{n,l}$ is the wavefunction for $n \geq 0$ energy level, with angular momentum $l$. Max HH dimension is 20. The fourth column is from Fig. 2 in Ref. \cite{Beren-Stieltjes} }
\begin{ruledtabular}
\begin{tabular}{lccc}
$l(n)$  & $\Psi_{0,l}$-EMM & $\Psi_{n,0}^2$-EMM & $\Psi_{n,0}^2$-BPQ \\
\hline
0 & $10^{-14}$ & $10^{-6}$ & $10^{-6}$ \\
1 & $10^{-12}$ & $10^{-5}$ & $10^{-5}$ \\
2 & $10^{-11}$ & $10^{-4}$ & $10^{-4}$ \\
\end{tabular}
\end{ruledtabular}
\end{table}

With regards to Table I, within the $\Psi$-EMM formulation, the ground state wavefunction in each angular momentum symmetry class must be nonnegative and amenable to EMM analysis. For $l=0$ the moment equation is $2E u(p+1) = p(p+1)u(p-1) + 2 u(p)$, $p \geq 0$ where  $u(0) = 1$. It yields the first entry in the second column. For the ground state wavefunction within each $l \geq 1$ class, the moment equation becomes $2Eu(p) = \big( p(p-1)-l(l+1)\big) u(p-2) + 2u(p-1)$, $p\geq 0$. After imposing a normalization on the two independent moments, it becomes a {\it one-variable} relation  (i.e. EMM: {\it missing moment order}, $m_s = 1$). This generates the other two entries in column two of Table I. Since  the $l=0$ case involves no independent moment variables, the convergence of the eigen-energy bounds is faster than for the $l\geq 1$ case. 

With regards to the $\Psi^2$-EMM formulation in Table I \cite{H1987A,H1987B}, we only focus on the $l=0$ class and compute the first three discrete energy states, as also done in Ref. \cite{Beren-Stieltjes}. In this case, the moment equation becomes $8E p u(p-1) = p(p-1)(p-2) u(p-3)+ 4(2p-1)u(p-2)$, for $p \geq 1$. This is identical  to Eq.(3) in Ref. \cite{Beren-Stieltjes} (typo noted). We cite the first three energy states in third column of Table I. We compare these to the results of the QPB analysis in Ref. \cite{Beren-Stieltjes} as given in Fig. 2 of that work. They are identical, since the corresponding moment equations involve no independent moment variables (i.e. only the energy is required to generate the moments). 

Table I shows the potential superiority of the convergence when EMM is applied to the wavefunction as opposed to the probability density. For the Bohr potential, $\Psi$-EMM is superior to $\Psi^2$-EMM and QPB (since they are identical calculations).

A better comparison between the $\Psi$-EMM,$\Psi^2$-EMM, and QPB is the octic anharmonic oscillator considered by Berenstein and Hulsey in Ref. \cite{BH-SDP-1}. This is given in Table II. Within the $\Psi$-EMM formulation, because of parity, the ground state ($\sigma =1$) is symmetric and positive; whereas the first excited state ($\sigma = -1$)  is odd. We can transform both into a Stieltjes moment analysis as done by Handy and Bessis \cite{HB1}. The $\Psi$ moment equation become $w_\sigma(p+4) = 8 w_\sigma(p+2) -4 w_\sigma(p+1) +8E w_\sigma(p) +16p(2p-\sigma) w_\sigma(p-1) $, $p\geq 0$. 

For the $\Psi^2$-EMM formulation, all the discrete states are associated with symmetric configurations, also allowing for a Stieltjes representation, as done in \cite{HB1}. The relevant moment equation becomes $ w(p+4) c_4(p) = \sum_{\ell = -1}^2 c_\ell(p) w(p+\ell)$, where $c_{-1}(p) = (4p^2-1)p $, $c_0(p) = 2E(2p+1)$, $c_1(p) = -2(p+1)$, $c_2(p) = 4p+6$, $c_{4}(p) = \frac{2p+9}{4}-1 $.

The results in Table II show that EMM applied to the wavefunction of the discrete state, when its signature is known, can improve (modestly) the bounds generated through either $\Psi^2$-EMM or QPB. The $\Psi^2$-EMM results are slightly inferior to QPB, but support our claim that the methods introduced forty years ago (i.e. EMM) are competitive with modern codes, to the order shown.

\begin{table*}[t] 
\caption{\label{tab:example}
Comparison of $\Psi$-EMM, $\Psi^2$-EMM, and QPB bounds for the octic anharmonic potential $V = \frac{1}{2}x^2-x^4+\frac{1}{8}x^8$ in Ref. \cite{BH-SDP-1}. Max dimension of relevant matrices $\leq 15$.  }
\begin{ruledtabular}
\begin{tabular}{lccc}
$E_n$  & $\Psi$-EMM & $\Psi^2$-EMM & $\Psi^2$-BPQ Ref.\cite{BH-SDP-1} \\
\hline
1 & $0.446987546< E_1< 0.446987569$ & $0.44698750 < E_1 < 0.44698757$ & $0.446987(5)\pm  2.86 \times 10^{-7} $ \\
2 & $1.97551562 < E_2 < 1.97551569$ & $1.9755154< E_2 < 1.9755160$ &$1.975515(7)\pm 2.06\times 10^{-7}$\\
3 &  & $4.8975814 < E_3 < 4.8975885$ & $4.897587(3) \pm 2.55\times 10^{-7}$ \\
4 &  & $9.051435 < E_4 < 9.051444$ & $9.05144(00) \pm 6.13 \times 10^{-7}$ \\
5 &  & $14.100801< E_5 < 14.100838$ & $14.10082(3) \pm 1.76\times 10^{-6} $ \\
\end{tabular}
\end{ruledtabular}
\end{table*}

\begin{table}[b] 
\caption{\label{tab:example}
Comparison of QPB results for $V(x) = ix^3$  with those generated through EMM. Maximum HH-EMM dimension 20  }
\begin{ruledtabular}
\begin{tabular}{cc}
BPQ Results& EMM Bounds   \\
\hline
$1.110 < E_0 < 1.190$ & $ 1.1562670718 <E_0<1.1562670721$  \\
$4.100 < E_1 < 4.110$ & $ 4.1092287509<E_1<4.1092287578$  \\
$7.550< E_2 < 7.565$ & $ 7.562273794<E_2< 7.562273999$  \\
\end{tabular}
\end{ruledtabular}
\end{table}

Recently, Khan and Rathod applied QPB to Non-hermitian systems \cite{KR}, studying the case $V(x) = ix^3$. Its moment equation is $4u(p+7) -4p(p+4)E u(p-1) -p(p-1)(p-2)(p+4) u(p-3) = 0$ (their Eq. 9) identical to that generated by its $|\Psi|^2$-EMM counterpart given in Ref.\cite{Hix3} (i.e. Eq.(29)).  They never cite the latter, or contrast their numerical results in their Table I, with those of Tables 1-5 in Ref. \cite{Hix3} (summarized in Table III of this Comment). 

Khan and Rathod also study the $V(x) = x^4+iax$ non-hermitian potential, with PT-symmetry breaking for special values of the parameter 'a'. They cite the work in Ref.\cite{HWang}, but never compare their numerical results with those in that reference, or acknowledge that it too is based on another {\it Positivity Quantization} formalism, $|\Psi|^2$-EMM \cite{Hix3}.  More remarkable, they overlook a very important paper published earlier that also examines the PT-symmetry breaking properties of the $V(x) =ix^3+iax$ potential \cite{Hix3ax} from the $|\Psi|^2$-EMM perspective, correcting erroneous results by other researchers.

\begin{table}[t] 
\caption{\label{tab:example}
Comparison of QPB (\cite{KR}) and EMM (\cite{HWang}) for ground state  for  $V(x) = x^4+iax$. PT-Symmetry Breaking behavior noted in the emergence of complex energy pairs at $a 3.17$. Maximum HH-EMM dimension 15  }
\begin{ruledtabular}
\begin{tabular}{ccl}
$a$ & BPQ & EMM Bounds   \\
\hline
3 & $E_0 \approx 2.62$ & $2.6226990571< \Re (E_0) <2.6226990573$  \\
3 &  & $\Im(E_0) = 0$ \\
3.17&   & $3.173839992< \Re(E_0) <173839997 $ \\
3.17&    &  $0.036578872<|Im(E)|<0.036578881$\\
5 & $\Re(E_0) \approx 4.24$ & $ 4.234< |Re(E_0(a=5)| < 4.239$\\
5& $\Im(E_0) \approx \pm 2.051i$&$2.051 < |Im(E_0)| < 2.056 $\\
\end{tabular}
\end{ruledtabular}
\end{table}

We  note that the QPB analysis for quantum scattering \cite{Beren-scat} has its counterpart in $|\Psi|^2$-EMM \cite{Handy-Scat}. Additionally, atomic scattering can be modeled by the Regge-pole formalism, which corresponds to a non-Hermitian system. EMM-Positivity quantization was applied to these problems as well \cite{Handy-Regge-1,Handy-Regge-2,Handy-Regge-3}. 

Other  QPB analysis explore the {\it Trigonometric Moment Problem}\cite{Beren-scat}, here too EMM has its counterpart \cite{HTrig, Mantica}. 

In summary, it is gratifying that the Positivity Quantization formalism introduced by Handy and Bessis, forty years ago (i.e. the Eigenvalue Moment Method), has been rediscovered and applied, with the benefit of improved algorithms, in an exciting new context that emphasizes operator algebras with relevance to forefront areas in field theory. EMM's basic structure incorporating moment equations, {\it Moment Problem} positivity constraints, convex optimization, and the generation of geometrically converging bounds on the discrete state energies (real or complex) are the guiding principles of this rediscovery. However, alternative, non-SDP methods are being developed within the broader framework of EMM, on effective, multidimensional, {\it Moment Representation Quantization Methods} exploiting orthogonal/weighted polynomial expansions, as suggested by the work in Refs. \cite{HV,H-PS,Check}.

\bibliography{Comment}

@ARTICLE{Giraud,
   author       = "C. R. Handy and B. G. Giraud and D. Bessis",
   title        =  "A Dynamical System Formulation of the Eigenvalue Moment Method",
   year         = "1991",
   journal      = "Phys.\ Rev.\ A",
   volume       = "44",
   pages        = "1991",
}

@ARTICLE{HB1,
   author       = "C. R. Handy and D. Bessis",
   title        =  "Rapidly Convergent Lower Bounds for the Schrodinger Equation Ground State Energy",
   year         = "1985",
   journal      = "Phys.\ Rev.\ Lett.",
   volume       = "55",
   pages        = "931",
}

@ARTICLE{HB2,
   author       = "C. R. Handy and D. Bessis and G. Sigismondi and T. R. Morley", 
   title        = "Generating Quantum Energy Bounds by the Moment Method: A  Linear Programming Approach",
   year         = "1988", 
   journal      = "Phys.\ Rev.\ A", 
   volume       = "37", 
   pages        = "4557",
}

@ARTICLE{HB3,
   author       = "C. R. Handy and D. Bessis and G. Sigismondi and T. R. Morley",
   title        = "Rapidly Converging Bounds for the Ground State Energy of Hydrogenic Atoms in Superstrong Magnetic Fields",
   journal      = "Phys.\ Rev.\ Lett.",
   volume       = "60", 
   pages        = "253",
   year         = "1988",
}

@ARTICLE{H1987A,
   author       = "C. R. Handy", 
   title        = "Moment Method Quantization of a Linear Differential Eigenvalue Equation for
$|\Psi|^2$", 
   journal      = "Phys. Rev. A", 
   volume       = "36", 
   pages        = "4411", 
   year         = "1987", 
}

@ARTICLE{H1987B,
   author       = "C. R. Handy", 
   title        = "Nonnegativity and Moment Quantization for $|\Psi|^2$", 
   journal      = "Phys.\ Lett.\ A", 
   volume       = "124", 
   pages        = "308", 
   year         = "1987", 
}

@ARTICLE{HTrig,
   author       = "C. R. Handy and G. Mantica and J. B. Gibbons", 
   title        = "Quantization of Lattice Schrodinger Operators via the Trigonometric Moment Problem", 
   journal      = "Phys.\ Rev\ A", 
   volume       = "39", 
   pages        = "3256", 
   year         = "1989", 
}

@ARTICLE{Mantica,
   author       = "G. Mantica and S. Mantica", 
   title        = "Exact Computation of the Spectra of Periodic Schrodinger Operators, and Electronic States of Modulated Super-Lattices", 
   journal      = "Phys.\ Rev\ B", 
   volume       = "46", 
   pages        = "7037", 
   year         = "1992", 
}

@ARTICLE{Hix3,
   author       = "C. R. Handy", 
   title        = "Generating Converging Eigenenergy Bounds for the Discrete States of the $- ix^3$ non-Hermitian Potential", 
   journal      = "J.\ Phys.\ A\ Math.\ Gen.", 
   volume       = "34", 
   pages        = "L271", 
   year         = "2001", 
   }

@ARTICLE{Hix3ax,
   author       = "C. R. Handy", 
   title        = "Generating Converging Bounds to the (Complex) Discrete States of the $P^2 + iX^3 + iaX$ Hamiltonian", 
   journal      = "J.\ Phys.\ A\ Math.\ Gen.", 
   volume       = "34", 
   pages        = "5065", 
   year         = "2001", 
   }

@ARTICLE{HWang,
   author       = "C. R. Handy and X. Q. Wang", 
   title        = "Spectral Bounds
for the PT-Breaking Hamiltonian $p^2 + x^4 + iax$", 
   journal      = "J.\ Phys.\ A\ Math.\ Gen.", 
   volume       = "36", 
   pages        = "11513", 
   year         = "2003", 
   }

@ARTICLE{Handy-Scat,
   author       = "C. R. Handy and Lishi Luo and Giorgio Mantica and Alfred Z. Msezane", 
   title        = "Exact bounds to one-dimensional potential scattering amplitudes through the classical theory of moments", 
   journal      = "Phys.\ Rev.\ A", 
   volume       = "38", 
   pages        = "490", 
   year         = "1988", 
   }

@ARTICLE{Handy-Regge-1,
   author       = "C. R. Handy and A. Z. Msezane", 
   title        = "Generation of Converging Regge-Pole Bounds: A New Formulation of Complex Rotation Quantization", 
   journal      = "J.\ Phys.\ A:Math.\ Gen.", 
   volume       = "34", 
   pages        = "L531", 
   year         = "2001", 
   }

@ARTICLE{Handy-Regge-2,
   author       = "C. R. Handy and A. Z. Msezane and Z. Yan", 
   title        = "Generation of Converging Regge Pole Bounds for Arbitrary Rational Fraction Scattering Potentials", 
   journal      = "J.\ Phys.\ A:Math.\ Gen.", 
   volume       = "35", 
   pages        = "6359", 
   year         = "2002", 
   }

@ARTICLE{Handy-Regge-3,
   author       = "61.	C. R. Handy and C. J. Tymczak and A. Z. Msezane", 
   title        = "High Precision Regge-Pole and Residues for Singular Scattering Potentials", 
   journal      = "Phys.\ Rev.\ A", 
   volume       = "66", 
   pages        = "050701 (R) ", 
   year         = "2002", 
   }

@ARTICLE{HTrallero,
   author       = "C. R. Handy and C. Trallero-Giner and A. H. Rodriguez", 
   title        = "Generating Bounds for the Discrete State Energy Values of the Infinite Quantum Lens Potential", 
   journal      = "J.\ Phys.\ A\ Math.\ Gen.", 
   volume       = "34", 
   pages        = "10991", 
   year         = "2001", 
   }

@ARTICLE{BH-SDP-1,
   author       = "D. Berenstein and G. Hulsey", 
   title        = "Semidefinite Programming Algorithm for the Quantum Mechanical Bootstrap", 
   journal      = "Phys.\ Rev.\ E", 
   volume       = "107", 
   pages        = "L-053301", 
   year         = "2023", 
   }

@ARTICLE{BH-SDP-2,
   author       = "D. Berenstein and G. Hulsey", 
   title        = "Bootstrapping more QM Systems", 
   journal      = "J.\ Phys.\ A:\ Math.\ Theo.", 
   volume       = "55", 
   pages        = "275304", 
   year         = "2022", 
   }

@ARTICLE{Hartnoll,
   author       = "X. Han and S. A. Hartnoll and J. Kruthoff", 
   title        = "Bootstrapping Matrix Quantum Mechanics", 
   journal      = "Phys.\ Rev.\ Lett.", 
   volume       = "125", 
   pages        = "041601", 
   year         = "2020", 
   }

@ARTICLE{Volcano,
   author       = "C. R. Handy and K. Appiah and D. Bessis ", 
   title        = "Moment-Problem Formulation of a Minimax Quantization Procedure", 
   journal      = "Phys.\ Rev.\ A", 
   volume       = "50", 
   pages        = "988", 
   year         = "1994", 
   }

@ARTICLE{Lin,
   author       = "H. W. Lin", 
   title        = "Bootstraps to Strings: Solving Random Matrix Models with Positivity.", 
   journal      = "J.\ High\ Energy\ Phys.", 
   volume       = "2020", 
   pages        = "90", 
   year         = "2020", 
   }

@ARTICLE{Beren-Stieltjes,
   author       = "D. Berenstein and G. Hulsey", 
   title        = "Anomalous Bootstrap on the Half-Line", 
   journal      = "Phys.\ Rev.\ D", 
   volume       = "106", 
   pages        = "045029", 
   year         = "2022", 
   }

@ARTICLE{Beren-scat,
   author       = "D. Berenstein and G. Hulsey", 
   title        = "One Dimensional Reflection in the Quantum Mechanical Bootstrap", 
   journal      = "Phys.\ Rev.\ D", 
   volume       = "109", 
   pages        = "025013", 
   year         = "2024", 
   }

@ARTICLE{KR,
   author       = "S. Kahn and H. Rathod", 
   title        = "Bootstrapping non-Hermitian Quantum Systems", 
   journal      = "Phys.\ Rev.\ D", 
   volume       = "111", 
   pages        = "105005", 
   year         = "2025", 
   }

@ARTICLE{Ali,
   author       = "F. Alizadeh", 
   title        = "Interior Point Methods in Semidefinite Programming with Applications to Combinatorial Optimization", 
   journal      = "SIAM\ J.\ Optim.", 
   volume       = "5", 
   pages        = "13-51", 
   year         = "1995", 
   }

@ARTICLE{K,
   author       = "J. E. Kelley", 
   title        = " The Cutting-Plane Methoid for Solving Convex Programs", 
   journal      = "SIAM\ J.\ Indus.\ and\ Appl.\ Math.", 
   volume       = "8", 
   pages        = "703-712", 
   year         = "1960", 
   }

@ARTICLE{DG,
   author       = "M. A. Duran and I. E. Grossmann", 
   title        = "An Outer Approximation Algorithm for a Class of Mixed-Integer Nonlinear Programs", 
   journal      = "Mathematical Programming", 
   volume       = "36", 
   pages        = "307-339", 
   year         = "1986", 
   }

@ARTICLE{VB,
   author       = "L. Vandenberghe and S. Boyd", 
   title        = "Semidefinite Programming", 
   journal      = "SIAM\ Rev.", 
   volume       = "38", 
   pages        = "49-95", 
   year         = "1996", 
   }

@BOOK{ST,
   author = "J. A. Shohat and J. D. Tamarkin",
   title = "The Problem of Moments",
   publisher = "American Mathematical Society",
   address = "Providence, R.I.",
   year = "1963",
   }

@ARTICLE{HV,
   author       = "C. R. Handy and D. Vrinceanu", 
   title        = "Orthogonal Polynomial Projections Quantization: A New Hill Determinant Method", 
   journal      = "J.\ Phys.\ A:\ Math.\ Theor", 
   volume       = "46", 
   pages        = "135202", 
   year         = "2013", 
   }

@ARTICLE{H-PS,
   author       = "C. R. Handy ", 
   title        = "Exact Christoffel-Darboux Expansions: A new, multidimensional, algebraic, eigenenergy bounding method", 
   journal      = "Physica Scripta", 
   volume       = "96", 
   pages        = "075201", 
   year         = "2021", 
   }

@ARTICLE{Check,
   author       = "C. R. Handy", 
   title        = "Orthonormal Polynomial Projection Quantization: An Algebraic Eigenenergy Bounding Method", 
   journal      = "Acta Polytechnica ", 
   volume       = "62", 
   pages        = "63", 
   year         = "2022", 
   }

\end{document}